\documentclass[aps,prl,reprint,superscriptaddress,amsmath,amssymb]{revtex4-2}
\usepackage[T1]{fontenc}
\usepackage{graphicx}
\usepackage{url}
\usepackage[colorlinks=true, linkcolor=blue, citecolor=blue, urlcolor=blue]{hyperref}
\newcommand{\Sb}{$^{123}$Sb}
\newcommand{\bra}[1]{\langle#1\rvert} 
\newcommand{\ket}[1]{\lvert#1\rangle} 
\newcommand{\braket}[1]{\langle#1\rangle} 

\newcommand{\MSV}{$\braket{ \mathbf{\hat{I}} } $}
\newcommand{\MSVabs}{$|\braket{ \mathbf{\hat{I}} } |$}
\newcommand{\Variance}{Var$(\hat{I}_\phi)$}

\def\scititle{
	Quantum spin squeezing and signal amplification with a single spin qudit
}

\begin{document}

\title{\scititle}

\author{Benjamin~Wilhelm}
\affiliation{School of Electrical Engineering and Telecommunications, UNSW Sydney, Sydney, Australia}
\affiliation{ARC Centre of Excellence for Quantum Computer Performance and Integration (QPI).}
\author{Anders~Kringh{\o}j}
\affiliation{School of Electrical Engineering and Telecommunications, UNSW Sydney, Sydney, Australia}
\author{Martin~Nurizzo}
\affiliation{School of Electrical Engineering and Telecommunications, UNSW Sydney, Sydney, Australia}
\author{Rocky~Y.~Su}
\affiliation{School of Electrical Engineering and Telecommunications, UNSW Sydney, Sydney, Australia}
\author{Arjen~Vaartjes}
\affiliation{School of Electrical Engineering and Telecommunications, UNSW Sydney, Sydney, Australia}
\author{Danielle~Holmes}
\affiliation{School of Electrical Engineering and Telecommunications, UNSW Sydney, Sydney, Australia}
\affiliation{ARC Centre of Excellence for Quantum Computer Performance and Integration (QPI).}
\author{Mark~R.~Van~Blankenstein}
\affiliation{School of Electrical Engineering and Telecommunications, UNSW Sydney, Sydney, Australia}
\affiliation{ARC Centre of Excellence for Quantum Computer Performance and Integration (QPI).}
\author{Xi~Yu}
\affiliation{School of Electrical Engineering and Telecommunications, UNSW Sydney, Sydney, Australia}
\author{Kai-Syang~Hsu}
\affiliation{School of Electrical Engineering and Telecommunications, UNSW Sydney, Sydney, Australia}
\affiliation{ARC Centre of Excellence for Quantum Computer Performance and Integration (QPI).}
\author{Alexander~M.~Jakob}
\affiliation{School of Physics, University of Melbourne, Melbourne, Australia.}
\author{Fay~E.~Hudson}
\affiliation{School of Electrical Engineering and Telecommunications, UNSW Sydney, Sydney, Australia}
\affiliation{Diraq Pty. Ltd., Sydney, NSW, Australia.}
\author{Kohei~M.~Itoh}
\affiliation{School of Fundamental Science and Technology, Keio University, Kohoku-ku, Yokohama, Japan.}
\author{Andrew~S.~Dzurak}
\affiliation{School of Electrical Engineering and Telecommunications, UNSW Sydney, Sydney, Australia}
\affiliation{Diraq Pty. Ltd., Sydney, NSW, Australia.}
\author{David~N.~Jamieson}
\affiliation{School of Physics, University of Melbourne, Melbourne, Australia.}
\author{Andrea~Morello}
\affiliation{School of Electrical Engineering and Telecommunications, UNSW Sydney, Sydney, Australia}
\affiliation{ARC Centre of Excellence for Quantum Computer Performance and Integration (QPI).}
\email{a.morello@unsw.edu.au}

\begin{abstract}
Spin squeezing was conceived to generate many-body entangled states and achieve metrological precision beyond the standard quantum limit. However, implementing it in spin ensembles remains experimentally demanding.
Here we demonstrate spin squeezing without many-body interactions. We apply nuclear electric resonance to a single high-spin \Sb~nucleus in silicon to realize a two-axis countertwisting action, predicted to saturate the Heisenberg limit of spin fluctuations. The resulting spin squeezed state achieves a reduction of the quantum projection noise by 6.6(3)~dB below the standard quantum limit.
By employing squeezing in a time-reversal protocol, we amplify a magnetic signal with a gain of up to 6.1(4)\,dB over the standard quantum limit. Our results establish high-spin nuclei as a promising new platform for quantum-enhanced metrology and open avenues for precise sensing using single-particle resources.
\end{abstract}

\maketitle

\noindent Quantum sensing exploits the properties of quantum systems to detect or amplify useful signals. Spin sensors are particularly interesting for their ability to access signals at the nanometer scale, giving rise to a wide range of applications from many-body physics~\cite{rovny2024nanoscale} to biology~\cite{aslam2023quantum}. Spin ensembles can be used to enhance the sensitivity, with measurement uncertainties limited by the projection noise of uncorrelated spins. For $N$ spins this limit, known as the standard quantum limit (SQL), scales as $1/\sqrt{N}$. Beating the SQL requires creating many-body correlations that redistribute quantum noise among collective observables~\cite{giovannetti2004quantum}. Under maximally useful entanglement, the sensitivity can approach the Heisenberg limit, scaling as $1/N$.

Spin squeezing~\cite{kitagawaSqueezedSpinStates1993, maQuantumSpinSqueezing2011} was introduced in this context as a powerful method of preparing an ensemble of spins in an entangled state whose uncertainty is reduced in one component at the expense of increased uncertainty in a conjugate component. Experimentally, it has been especially successful in clean atomic systems such as cold atomic ensembles~\cite{maoQuantumenhancedSensingEchoing2023a, hemmerSqueezingAngularMomentum2021,hostenMeasurementNoise1002016}, trapped ions~\cite{bohnetQuantumSpinDynamics2016, frankeQuantumenhancedSensingOptical2023}, and Rydberg atom arrays~\cite{ecknerRealizingSpinSqueezing2023, bornetScalableSpinSqueezing2023}. In solid-state spin systems, dipolar interactions have been used to create entangled pairs for enhanced sensing~\cite{zhou2025entanglement} and spin squeezing in dense ensembles~\cite{wu2025spin}, but major challenges remain, namely performing spin-projection-noise-limited readout of spin ensembles, and creating deterministic many-body spin interactions while maintaining local controllability of the quantum states. 

In this work we report the experimental demonstration of spin squeezing and signal amplification beyond the SQL in a silicon nanoelectronic device, without resorting to many-body interactions. We use the nuclear spin of a single antimony atom~\cite{asaadCoherentElectricalControl2020,fernandezdefuentesNavigating16dimensionalHilbert2024} as a native high-dimensional quantum system, i.e. a qudit, with Hilbert space dimension $d=8$. This large Hilbert space can support the creation and manipulation of nonclassical spin states~\cite{yuSchrodingerCatStates2025,vaartjesCertifyingQuantumnessNuclear2025}. The system offers high-fidelity, near-quantum-nondemolition single-shot readout~\cite{vaartjes2026maximizing} that, combined with universal covariant SU(2) rotations~\cite{yuSchrodingerCatStates2025}, allows direct measurement of any spin operator and its variance. 

We create spin squeezing using two-axis countertwisting (TACT). The method was proposed at the very beginning of this field of research~\cite{kitagawaSqueezedSpinStates1993}, but it took more than thirty years for it to be experimentally implemented. In spin ensembles, TACT requires sophisticated Hamiltonian engineering and time-averaged dynamics~\cite{millerTwoaxisTwistingUsing2024,luoHamiltonianEngineeringCollective2025} that, to date, have resulted in modest signal amplification (6.7\%, or 0.56~dB, in Ref.~\cite{gaoSignalAmplificationSolidstate2025}). In our single-atom qudit, TACT is obtained by simultaneously driving two nuclear electric resonance (NER) transitions~\cite{asaadCoherentElectricalControl2020} related to the nucleus' electric quadrupole moment. We characterize the dynamics of a coherent spin state undergoing TACT and demonstrate a reduction of the spin operator's variance by down to $-6.6(3)$~dB below the SQL.
By using a time-reversal type protocol~\cite{davisApproachingHeisenbergLimit2016, colomboTimereversalbasedQuantumMetrology2022}, we are able to access metrological usefulness beyond squeezing, and amplify magnetic signals with a gain of up to $6.1(4)$~dB over the SQL.

\section*{Two-axis countertwisting on a \Sb ~atom}
A spin $I>1/2$ (be it a single high-spin object, or the collective spin of a group of spin-1/2 atoms) can be squeezed by introducing in its Hamiltonian a term of the form $\chi \hat{I}_z^2$, with $\chi$ the strength of the twisting interaction. Starting from a coherent spin state (CSS) along the equator of the Bloch sphere, this term introduces a one-axis twisting (OAT) action and shears the spin quasiprobability distribution. However, OAT causes a `swirliness'~\cite{kitagawaSqueezedSpinStates1993} such that the resulting squeezed state is not oriented along a geodesic of the Bloch sphere, and its variance $\mathrm{Var}(\hat{I}_\perp)$ in the plane perpendicular to the Bloch vector $\mathbf{\hat{I}} = (\hat{I}_x, \hat{I}_y, \hat{I}_z)$ remains higher than the minimum value permitted by the spin size. 

The idea of TACT was introduced to address this shortcoming~\cite{kitagawaSqueezedSpinStates1993}. By simultaneously twisting clockwise and anticlockwise around two orthogonal axes, the distribution is stretched along a geodesic and squeezed along its perpendicular one. The resulting variance, $\mathrm{Var}(\hat{I}_\perp) \rightarrow 1/2$ for $I\rightarrow \infty$, saturates the Heisenberg limit for quantum phase estimation. The Hamiltonian required for TACT is:
\begin{equation}
\label{eq:TACTHamiltonian}
    \hat{\mathcal{H}}_\mathrm{TACT}/h = \dfrac{\chi}{2i}(\hat{I}_+^2 - \hat{I}_-^2).
\end{equation}

\begin{figure}[ht!]
    \centering
    \includegraphics[width=\columnwidth]{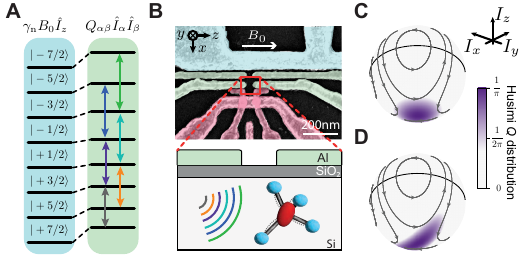}
    \caption{\textbf{Spin squeezing with an 8-dimensional qudit in silicon.} \textbf{A}, Energy level diagram of the ionized $^{123}$Sb donor. A magnetic field $B_0$ along the $z$-direction causes an equal Zeeman splitting $\gamma_\mathrm{n}B_0$ between the 8 energy levels. A quadrupole term $Q_{\alpha\beta} \hat{I}_\alpha \hat{I}_\beta$ introduces a nonlinear shift to the energy levels, making each transition individually addressable. Oscillating electric fields at frequencies indicated by the colored arrows are used to implement $\Delta m_I = \pm 2$ transitions. \textbf{B}, False color scanning electron micrograph of a device identical to the one used in this work~\cite{MaterialsNote}. A single electron transistor (pink) in the proximity of the donor implantation window (red rectangle) is used to read out the donor's spin state. A broadband microwave antenna (cyan) is used for electron spin resonance and nuclear magnetic resonance.
    Donor gates (green) control the potential of the donor. Oscillating voltages on one of the donor gates are used to modulate the electric field gradient at the donor position.
    The cross section along the donor gates shows the \Sb~donor inside the Si lattice being excited by a multi-frequency oscillating voltage, implementing the two-axis countertwisting Hamiltonian.
    Simulated evolution of the Husimi Q distribution from a coherent spin state along $z$ (\textbf{C}) to a spin squeezed state (\textbf{D}). Black arrows indicate the state evolution according to the two-axis countertwisting Hamiltonian. The initially circular state distribution (purple) becomes antisqueezed, i.e. elongated, along the $y$-direction, while squeezed in the $x$-direction.
    }
    \label{fig:Figure_1_overview}
\end{figure}

Here we wish to obtain Eq.~(\ref{eq:TACTHamiltonian}) starting from the Hamiltonian of an ionized antimony donor, which reads:
\begin{equation}
\label{eq:H_ion}
\hat{\mathcal{H}}_{D^{+}}/h = -\gamma_{\rm n}B_{0}\hat{I}_z+\sum_{{\alpha,\beta\in\{x,y,z\}}} Q_\mathrm{\alpha\beta}(t) \hat{I}_\mathrm{\alpha}\hat{I}_\mathrm{\beta},
\end{equation}
where $h$ denotes the Planck constant, $\gamma_\mathrm{n} = 5.51\,\mathrm{MHz/T}$ the gyromagnetic ratio of the \Sb~nucleus, $B_0=1.38$~T the applied magnetic field, $\{x,y,z\}$ the cartesian axes defined in Fig.~\ref{fig:Figure_1_overview}B, $\hat{I}_\alpha$ the spin-7/2 operators along the $\alpha$-axis and $Q_{\alpha\beta}(t)$ the strength of the quadrupole interaction with an electric field gradient at the donor position~\cite{Franke2015InteractionDonors, asaadCoherentElectricalControl2020}. Since $\gamma_{\rm n}B_0 \gg Q_{\alpha\beta}$, the eigenstates of (\ref{eq:H_ion}) are almost exactly the $\ket{m_I}$ eigenstates of $\hat{I}_z$~\cite{vaartjes2026maximizing}. Transitions between the $\ket{m_I}$ states are individually addressable, thanks to the quadrupole shift, $f_{\rm q} \approx 17.5$~kHz, arising from the $Q_{\alpha\beta}$~terms.

Arriving at Eq.~(\ref{eq:TACTHamiltonian}) from Eq.~(\ref{eq:H_ion}) involves two steps. First, we represent the spin in a generalized rotating frame (GRF)~\cite{leuenbergerGroverAlgorithmLarge2003} defined by the 7 transition frequencies $f_k (k=1\ldots2I)$ between adjacent pairs of states $\ket{m_I}\leftrightarrow \ket{m_{I}+1}$~\cite{yuSchrodingerCatStates2025}. The GRF cancels the static components of the Hamiltonian, both the linear and the quadratic terms. Second, we modulate the terms in the quadrupole interaction that are nonlinear in the transversal direction ($\hat{I}_x^2, \hat{I}_y^2, \hat{I}_x\hat{I}_y, \hat{I}_y\hat{I}_x$), by applying to a metallic gate (Fig.~\ref{fig:Figure_1_overview}B) a 6-tone oscillating voltage of the form $V_{\rm g}(t) = V_{\rm gDC} + V_{\rm gAC}\sum_{k=1}^6 \cos[2\pi (f_k+f_{k+1})+\varphi_{\rm s}]$. This electric field induces nuclear electric resonance (NER)~\cite{asaadCoherentElectricalControl2020,fernandezdefuentesNavigating16dimensionalHilbert2024} transitions that change the spin projection by $\Delta m_I = \pm 2$ (see Supplementary Text, Nuclear electric resonance). Driving all 6 $\Delta m_I = \pm 2$ transitions simultaneously creates a Hamiltonian contribution that, in the GRF, has nonzero elements only on the second off-diagonals. It can be written as
$\mathcal{\hat{H}}_\mathrm{TACT}/h = \dfrac{\chi}{2i}(\hat{I}_+^2e^{-i\varphi_\mathrm{s}}  - \hat{I}_-^2e^{i\varphi_\mathrm{s}})$, i.e. precisely the TACT Hamiltonian (\ref{eq:TACTHamiltonian}), where $\varphi_{\rm s}$ determines the axes about which the twisting action occurs in the GRF, and the directions of squeezing and antisqueezing (see Supplementary Text, Two-axis countertwisting from nuclear electric resonance).

\section*{Experimental spin squeezing}

\begin{figure}[ht]
    \centering
    \includegraphics[width=\columnwidth]{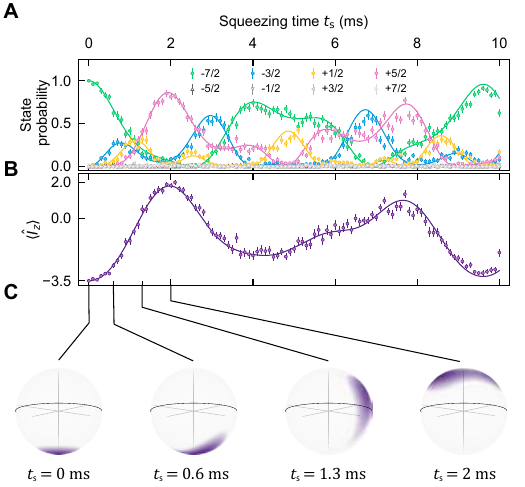}
    \caption{\textbf{Evolution of a $\ket{-7/2}$ coherent spin state under two-axis countertwisting}
    \textbf{A}, Evolution of the state populations of $\ket{m_I}$ eigenstates as a function of squeezing time $t_\mathrm{s}$. Error bars here and throughout the manuscript represent $1\sigma$ standard error. Since the squeezing operator is parity preserving, only every second state is being populated. Solid lines represent evolution under equation~(\ref{eq:TACTHamiltonian}) without any imperfections.
    \textbf{B}, Expectation value $\braket{ \hat{I}_z }$ as a function of squeezing time. The solid line represents a fit to the ideal Hamiltonian to extract $\chi = 37.78(9)$~Hz.
    \textbf{C}, Husimi Q distributions of the reconstructed states $\rho$ at different evolution times $t_\mathrm{s}$. See Supplementary Movie S1 for an animation of the spin evolution under TACT.
    }
    \label{fig:Figure2_TactEvolution}
\end{figure}

A spin subjected to the TACT Hamiltonian evolves according to the squeezing operator $\zeta(t_\mathrm{s}) = e^{-it_\mathrm{s}\mathcal{\hat{H}}_\mathrm{TACT}/\hbar}$, with $t_{\rm s}$ the squeezing time. Here we use the Husimi Q quasiprobability distribution~\cite{goldberg2020extremal} to visualize the evolution of the spin state under TACT dynamics (Fig.~\ref{fig:Figure_1_overview}C, D).
We initialize the \Sb~spin in the $\ket{-7/2}$ state, and monitor the evolution of the state by measuring the populations of the $\ket{m_I}$ states after evolving with $\zeta(t_\mathrm{s})$ (Fig.~\ref{fig:Figure2_TactEvolution}A).

The populations of the $\hat{I}_z$ eigenstates $\ket{m_I}$ of the spin during the squeezing operation follow the dynamics predicted by equation~(\ref{eq:TACTHamiltonian}).
Since the TACT Hamiltonian is quadratic in the $\hat{I}_\pm$ operators, the squeezing operator preserves the parity of the time-evolved states. Starting from the $\ket{-7/2}$ state, only the $\ket{-3/2},\ket{+1/2},\ket{+5/2}$ states can be populated, whereas all others are skipped.
From the state populations, we are able to compute the $\braket{\hat{I}_z}$ expectation value (Fig.~\ref{fig:Figure2_TactEvolution}B). Using a fit to Eq.~(\ref{eq:TACTHamiltonian}) we extract the interaction strength $\chi = 37.78(9)$~Hz. 

We can get a more accurate picture of the spin's evolution by performing state tomography~\cite{yuSchrodingerCatStates2025} of the squeezed spin state and reconstructing its density matrix $\rho$. We generate the covariant SU(2) rotation required for the tomography protocol by applying a multi-frequency nuclear magnetic resonance pulse~\cite{yuSchrodingerCatStates2025}, resulting in a rotation operator of the form
\begin{equation}
    \hat{R}(\theta, \phi) = \exp\left[-i\frac{\theta}{2}(\hat{I}_x\cos\phi+\hat{I}_y\sin\phi) \right],
    \label{eq:GlobalRotation}
\end{equation}
where $\theta$ is the rotation angle and $\phi$ is the longitude of the rotation axis within the equator of GRF. From the computed Husimi Q distributions (Fig.~\ref{fig:Figure2_TactEvolution}C) of the reconstructed density matrices we can observe how the state evolves from a CSS into a squeezed Gaussian spin state as $t_\mathrm{s}$ is increased up to $0.6$~ms. After that, the state evolves into an oversqueezed, non-Gaussian spin state whose Husimi Q distribution splits and is distributed around both the $+y$ and $-y$ axis, as shown for  $t_\mathrm{s} = 1.3$~ms. At $t_\mathrm{s} = 2$~ms the state evolves almost exactly into the $\ket{+5/2}$ eigenstate, with its Husimi function forming a ring below the north pole of the sphere.

\section*{Quantifying the squeezing}

For quantum metrology with squeezed states, the metrological gain in a Ramsey-type experiment is directly linked to the Wineland squeezing parameter $\xi_{\rm R}^2$ that is commonly used for many-body systems 
consisting of $N$ spin-1/2 particles~\cite{winelandSpinSqueezingReduced1992}.
For collective spin dynamics that preserve permutation symmetry, the symmetric subspace of $N$ spin-1/2 particles forms an irreducible SU(2) representation with total spin $N/2$, and is therefore equivalent to a single spin $I = N/2$ system. For such a single high-spin system, the squeezing parameter can be defined as
\begin{equation}
    \xi_{\rm R}^2 = \dfrac{2I\mathrm{min}
        [ \mathrm{Var}
        (\hat{I}_\perp)]}
    {|\braket{\mathbf{\hat{I}}}|^2},
    \label{eq:WinelandSqueezing}
\end{equation}
where $\mathrm{min}[\mathrm{Var}(\hat{I}_\mathbf{\perp})]$ denotes the minimum variance in the plane perpendicular to the Bloch vector $\mathbf{\hat{I}} = (\hat{I}_x, \hat{I}_y, \hat{I}_z)$. In many-body systems, $\xi_{\rm R}^2 < 1$ signals a metrological advantage over the SQL and certifies the presence of entanglement. As there is no notion of entanglement in a single high-spin system, $\xi_{\rm R}^2 < 1$ witnesses the creation of a nonclassical qudit state~\cite{pezzeQuantumMetrologyNonclassical2018}.

\begin{figure*}[ht!]
    \centering
    \includegraphics[width=\linewidth]{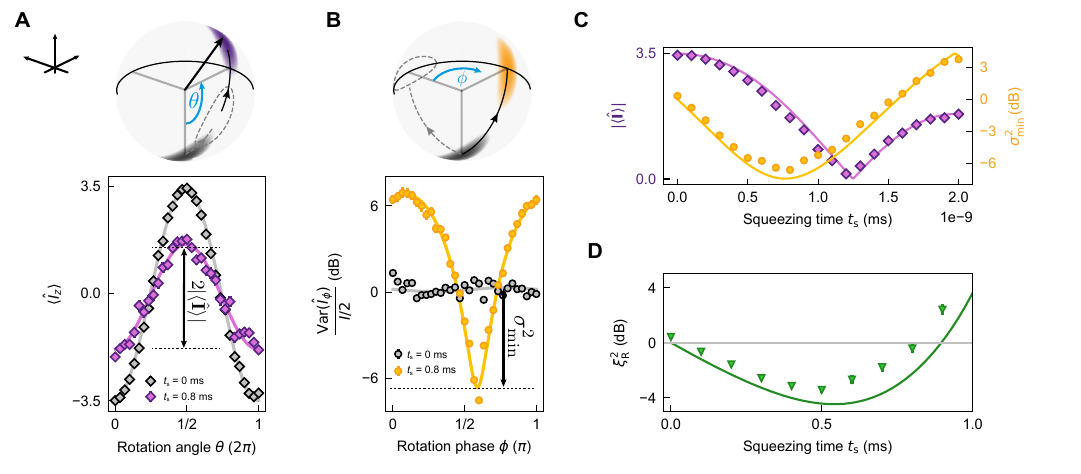}
    \caption{
    \textbf{Analysis of the mean spin vector and variance of a $\ket{-7/2}$ state after squeezing.}
    \textbf{A}, The squeezed state along $z$ (gray ellipse) is rotated by $R(\theta, \phi = 0)$ to different positions in the $xz$-plane (full purple ellipse) leading to a sinusoidal oscillation of the measured $\braket{ \hat{I}_z }$.
    For different squeezing times $t_\mathrm{s}$ we extract $|\braket{ \hat{\mathbf{I}}}|$ from a sinusoidal fit (solid lines).
    \textbf{B}, By rotating the squeezed state along different axes onto the equator with $R(\theta = \pi/2, \phi)$ we can measure the normalised variance $\mathrm{Var}(\hat{I}_\phi)/(I/2)$ orthogonal to the mean spin direction. From the fitted data we extract the minimum variance reduction $\sigma^2_\mathrm{min}$. 
    \textbf{C}, Magnitude of the Bloch vector (purple) and variance reduction (yellow) as a function of squeezing time.
    Lines represent dynamics under the ideal TACT Hamiltonian from Eq.~(\ref{eq:TACTHamiltonian}).
    \textbf{D}, Evolution of the  squeezing parameter $\xi^2_{\rm R}$ measured in the experiment (triangles), compared to the ideal evolution (solid line). The horizontal gray line represents the SQL.
    }
    \label{fig:Figure3_AnalyseVariance}
\end{figure*}

In order to quantify $\xi_{\rm R}^2$, we first determine the magnitude and direction of the Bloch vector \MSV.
For a system evolving under equation~(\ref{eq:TACTHamiltonian}), only the magnitude \MSVabs~is expected to change while the direction stays oriented along $z$.
We verify this by applying SU(2)-covariant rotations of the form $R(\theta, \phi)$ with $\phi = 0$ and $ \theta \in (0, 2\pi)$ to squeezed states $\ket{\psi(t)} = \zeta(t)\ket{-7/2}$ (Fig.~\ref{fig:Figure3_AnalyseVariance}A).
We obtain the magnitude \MSVabs$(t_\mathrm{s})$ and its orientation as a function of squeezing time from a sinusoidal fit to the data (see Supplementary Text, Extracting the Bloch vector and orthogonal variance).

Next, we quantify the change of the variance \Variance, where $\hat{I}_\phi = \hat{I}_x\sin(\phi)-\hat{I}_y\cos(\phi)$ defines the spin operator in the $xy$-plane perpendicular to the $z$-direction.
For this, the state is rotated to the equatorial plane of the Bloch sphere (Fig.~\ref{fig:Figure3_AnalyseVariance}B) with an SU(2) rotation $R(\pi/2, \phi)$. From the measured state populations, we calculate the $\braket{\hat{I}_z}$ expectation value and variance and use the jackknife resampling method~\cite{wuJackknifeBootstrapOther1986} to compute the error bar for \Variance.
For $t_\mathrm{s} = 0$ the spin is in a CSS with an isotropic variance $\mathrm{Var}(\hat{I}_\phi) = I/2,~ \forall \ \phi$ as the state is circularly symmetric. 

For squeezing time $t_\mathrm{s} = 0.8$~ms we observe a strong modulation of the variance with $\phi$ (Fig.~\ref{fig:Figure3_AnalyseVariance}B). Considering the normalized variance $\sigma^2(t_\mathrm{s}) = \mathrm{Var}(\hat{I}_\phi(t_\mathrm{s}))/(I/2)$ we find a dip of $\approx -6$~dB at $\phi_0 \approx \pi/2$, and an increase of $\sigma^2$ of the same magnitude around $\phi \approx 0, \pi$. The two extrema can be interpreted as either the squeezed or antisqueezed axis being aligned with the projective measurement basis $\hat{I}_z$. From a sinusoidal fit (see Supplementary Text, Extracting the Bloch vector and orthogonal variance), we extract the minimum variance $\sigma^2_\mathrm{min}(t_\mathrm{s})$.

From the dynamics shown in Fig.~\ref{fig:Figure3_AnalyseVariance}C, we observe a clear time dependence of \MSVabs$(t_\mathrm{s})$ and $\sigma^2_\mathrm{min}(t_\mathrm{s})$ as a function of $t_\mathrm{s}$.
As the initial state is stretched into a `Wigner banana'~\cite{dowlingWignerDistributionGeneral1994}, both \MSVabs$(t_\mathrm{s})$ and $\sigma^2_\mathrm{min}(t_\mathrm{s})$ are initially reduced.
Due to the finite size of the phase space, the Husimi Q distribution first splits into two parts that are oriented around $+y$ and $-y$, leading to \MSVabs$ = 0$ (see  Fig.~\ref{fig:Figure3_AnalyseVariance}C). Later, the two far-apart ends of the state constructively interfere on the north-pole, which manifests itself as an increase in \MSVabs.
Compared to the numerical solution of equation~(\ref{eq:TACTHamiltonian}) (solid line in Fig.~\ref{fig:Figure3_AnalyseVariance}C), we find a systematically lower value of \MSVabs$(t_\mathrm{s})$ which we attribute to imperfections of the SU(2) rotation $R(\theta, \phi)$, leading to a lower contrast of the sinusoid obtained from the fit (see Supplementary Text, Modeling experimental imperfections).
The minimum normalized variance first decreases as a result of the squeezing operation, reaching at $t_\mathrm{s} = 0.8$~ms a minimum of $-6.6(3)$~dB below the SQL. At later times the normalized variance increases to $>0$~dB as the system converges to the $\ket{+5/2}$ eigenstate (see Figure~\ref{fig:Figure2_TactEvolution}B) with isotropic variance.

With \MSVabs~and \Variance~we can now determine the squeezing parameter $\xi_{\rm R}^2$ according to Eq.~(\ref{eq:WinelandSqueezing}). The initial decrease to the minimum squeezing $\xi_{\rm R}^2 = -3.4(2)$~dB qualitatively agrees with the theoretical prediction (Fig.~\ref{fig:Figure3_AnalyseVariance}D). This value deviates from the theoretical limit of $-4.5$~dB due to imperfections in the SU(2) rotations, decoherence caused by electrical noise, and state preparation and measurement (SPAM) errors (see Supplementary Text, Modeling experimental imperfections, for details on the error model).

\section*{Scaling of spin squeezing with effective spin size}
\begin{figure*}[ht!]
    \centering
    \includegraphics[width=\linewidth]{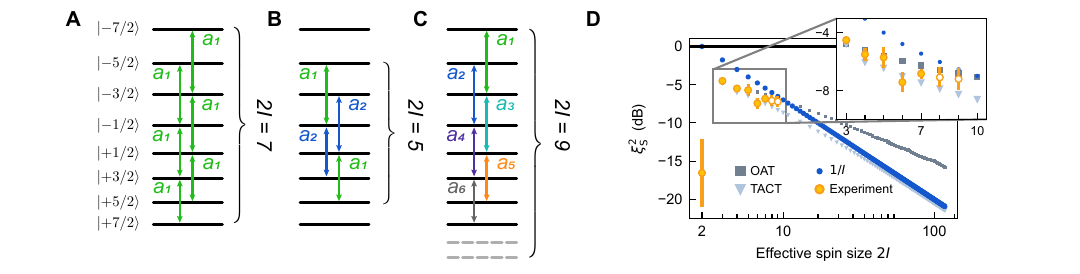}
    \caption{\textbf{Scaling of spin squeezing.} For ease of comparison  with the spin ensembles literature, the effective spin size is defined as $2I$. \textbf{A} TACT in the full spin~$7/2$. Choosing equal amplitudes $a_1$ for all the NER driving tones implements directly the spin-$7/2$ TACT Hamiltonian, Eq.~(\ref{eq:TACTHamiltonian}).
    \textbf{B} TACT in a subspace. A smaller spin, e.g. $I=5/2$, can be emulated by initializing in $\ket{-5/2}$ and adjusting the amplitudes $a_1, a_2$ of the NER drives.
    \textbf{C} TACT in a superspace. The initial TACT action can be emulated on spin values larger than the physical size of the \Sb~nucleus, e.g. $I=9/2$, by starting in $\ket{-7/2}$ and choosing different driving amplitudes $a_1, a_2, ...,a_6$.
    \textbf{D} Scaling of the 
    Kitagawa-Ueda squeezing parameter $\xi_\mathrm{S}^2$ as a function of effective spin size. Dots are experimental values (open dots indicate emulations beyond the physical $I=7/2$ size of the \Sb~nucleus). Rectangles and triangles represent the theoretical (ideal) values for OAT and TACT, respectively. Blue dots represent the Heisenberg scaling $\xi_{\rm S}^2\propto 1/I$.
    }
    \label{fig:Figure4_SubspaceSqueezing}
\end{figure*}

The remarkable feature of TACT is its ability to generate squeezed states that saturate the Heisenberg limit~\cite{yukawa2014precision}.
Unlike OAT, where the variance scales as $N^{\frac{1}{3}}$, TACT can generate squeezed states whose variance approaches the constant value 1/2~\cite{kitagawaSqueezedSpinStates1993}.
While the total spin $I = N/2 = 7/2$ of a single \Sb~ nucleus is fixed, within the GRF we can emulate the dynamics of smaller spin sizes by initializing the spin in a state with $|m_I|<7/2$ and tailoring the amplitudes of the 6 NER driving tones to create TACT in the relevant subspace (see Fig.~\ref{fig:Figure4_SubspaceSqueezing}A and Supplementary Text, TACT in subspaces and superspaces).
Remarkably, we can even emulate TACT in a superspace with $I>7/2$, since for small $t_\mathrm{s}$ the dynamics are well approximated by using only the 8 levels existing in the physical $I=7/2$ system.
However, it is not possible to emulate a length of the Bloch vector \MSVabs$>7/2$, which means we cannot estimate the Wineland squeezing parameter $\xi_{\rm R}^2$. Instead, we use the Kitagawa-Ueda squeezing parameter $\xi_\mathrm{S}^2 = \min [\mathrm{Var}(I_\phi)]/(I/2)$, which compares the measured minimum variance against the theoretical value $I/2$ expected for the CSS of a spin $I$ and is therefore equivalent to the minimum of the normalized variance $\sigma^2$.
Given the convergence $\mathrm{Var}(I_\phi)\rightarrow1/2$ for large $I$~\cite{kitagawaSqueezedSpinStates1993}, a squeezed spin state generated by TACT thus exhibits Heisenberg scaling $\xi^2_\mathrm{S} \propto 1/I$. 

Figure~\ref{fig:Figure4_SubspaceSqueezing}B shows the measured $\xi^2_\mathrm{S}$ as a function of effective spin size, defined as $2I \equiv N$ for ease of comparison with the spin ensembles literature. 
In the special case of a spin-1 system, for both OAT and TACT the system evolves into the Schr\"odinger cat state $(\ket{1}+\ket{-1})/\sqrt{2}$, which coincides with the $m_I=0$ eigenstate of the $I_x$ operator and has thus \Variance$=0$ in the $x$~direction; our measurement yields $\xi_\mathrm{S}^2=-16(4)$~dB.
OAT and TACT are expected to yield almost identical results for $2I = 3$, whereas TACT starts to beat OAT for $2I > 3$. Despite experimental imperfections, our TACT-squeezed states systematically beat the theoretical limit expected from OAT; the trend only breaks down in the emulated superspace $2I=9$.

\section*{Signal amplification with squeezed states}

\begin{figure*}[ht!]
    \centering
    \includegraphics[width=\linewidth]{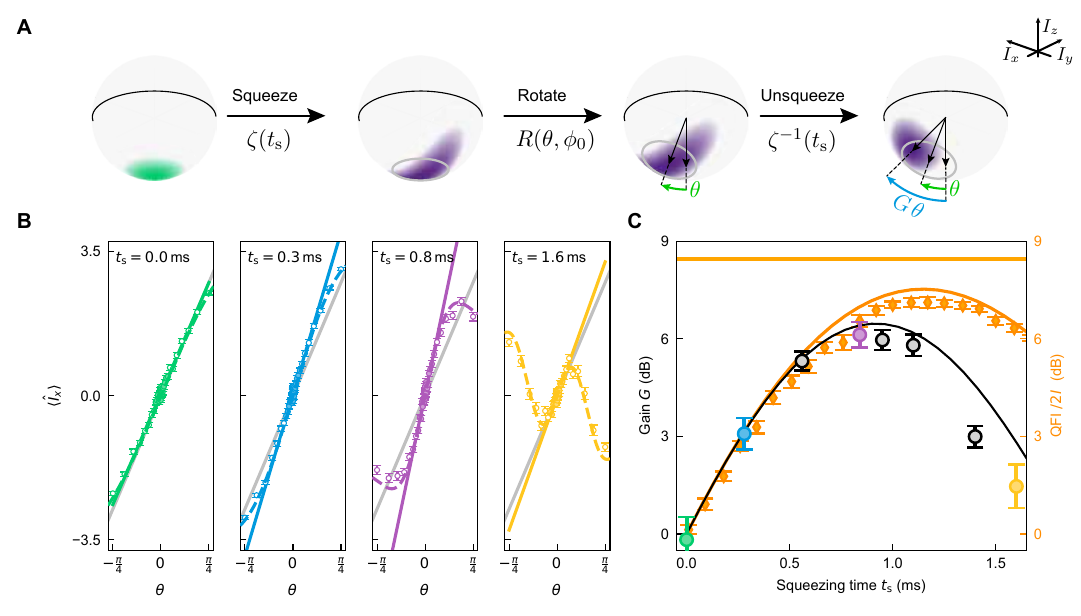}
    \caption{\textbf{Signal amplification with a time-reversal sequence}
    \textbf{A}, Illustration of the signal amplification protocol. Starting from a CSS $\ket{-7/2}$ (green) we create a squeezed state (purple) by applying  $\zeta(t_\mathrm{s})$. The signal to be measured rotates the state by $R(\theta, \phi_0)$ along the antisqueezed direction. We undo the squeezing by applying the inverse operation $\zeta^{-1}(t_\mathrm{s})$, resulting in an amplified displacement $\textsl{G}\theta$ compared to the rotated CSS (gray circle).
    \textbf{B}, $\braket{\hat{I}_x}$ expectation value as a function of small rotation angle $\theta$ and for different squeezing times $t_\mathrm{s}$.
    The solid colored lines show a linear fit, not including the hollow data points, to extract the slope $\partial \braket{ \hat{I}_x(\theta,t_{\rm s}) }/\partial\theta $ at $\theta \approx 0$.
    Dashed lines represent numerical simulations of the ideal dynamics.
    Solid silver lines show the theoretical slope for a CSS.
    \textbf{C}, Metrological gain $\textsl{G}$ as a function of squeezing time $t_\mathrm{s}$ extracted from the slopes and QFI obtained from density matrix reconstruction. Solid lines show the model predictions in the ideal case.
    }
    \label{fig:Figure5_Metrology}
\end{figure*}

Quantum states generated by TACT are valuable resources for quantum metrology. Their quantum Fisher information (QFI, see Supplementary Information) approaches the Heisenberg limit at times later than the optimal squeezing time~\cite{kajtochQuantumDynamicsGenerated2015}.
We access the metrological usefulness of these oversqueezed states by implementing time-reversal based magnetic sensing~\cite{davisApproachingHeisenbergLimit2016, colomboTimereversalbasedQuantumMetrology2022, andersPhaseMagnificationTwoaxis2018}, where the original squeezing interaction is reversed by changing the phase $\varphi_\mathrm{s}$ of the driving field by $\pi$ (Fig.~\ref{fig:Figure5_Metrology}A). This method allow us to access metrologically useful states via an $\braket{\hat{I}_z}$ measurement, and is robust against the SPAM errors~\cite{andersPhaseMagnificationTwoaxis2018} that affect the squeezing parameter $\xi_{\rm R}^2$ (Fig.~\ref{fig:Figure3_AnalyseVariance}D).
We illustrate the method by amplifying a magnetic signal created by our microwave antenna, resulting in a rotation $R(\theta, \phi_0)$ inserted between the squeezing and unsqueezing interaction, with angle $\theta \in (-\pi/4, \pi/4)$ along the antisqueezed axis determined by $\phi_0$.
With this protocol, a state that was previously squeezed will experience a larger rotation compared to a CSS.
A final $\pi/2$ covariant rotation is applied to measure the $\braket{\hat{I}_x}$ expectation value. 

We measure the signal amplification as a function of squeezing time $t_\mathrm{s}$ and compare it to the case of a CSS (Fig.~\ref{fig:Figure5_Metrology}B).
The slope $\textsl{S}(t_{\rm s}) =   \partial \braket{ \hat{I}_x(\theta,t_{\rm s}) }/\partial\theta $ initially increases with $t_{\rm s}$, indicating a gain in sensitivity, at the expense of a reduced dynamic range caused by the finite size of the Hilbert space, most prominent for $t_\mathrm{s}>0.8$~ms and $|\theta| \gg 0$. For $t_\mathrm{s} > 1.1$~ms this effect becomes even stronger, eventually leading to a decrease in the sensitivity.

The metrological gain is defined as $\textsl{G}(t_{\rm s}) = \left(\frac{\textsl{S}(t_{\rm s})}{\textsl{S}_\mathrm{CSS}}\right)^2$, where $\textsl{S}_\mathrm{CSS} = 7/2$ is the slope associated a spin-7/2 CSS ($t_{\rm s}=0$). As expected from theory, the gain first increases with $t_\mathrm{s}$, and reaches a maximum of $\textsl{G} =6.1(4)$~dB near $t_\mathrm{s} \approx 1$~ms, much later than the optimal squeezing time $0.6~$ms (see Fig.~\ref{fig:Figure5_Metrology}C). This is because the QFI, which sets the achievable metrological precision, peaks later than the optimal squeezing time~\cite{kajtochQuantumDynamicsGenerated2015, strobelFisherInformationEntanglement2014}. From the reconstructed density matrices for different $t_\mathrm{s}$ we find that the QFI increases even beyond the maximum gain measured, indicating that in principle an even higher metrological gain can be achieved from the TACT interaction. However, accessing this higher metrological gain requires a different observable from $\braket{\hat{I}_z}$.


\section*{Conclusion and outlook}

Our work demonstrates a new paradigm for quantum sensing, where spin squeezing and signal amplification beyond the SQL are obtained without resorting to many-body interactions. 
We found excellent agreement of the observed spin dynamics with  theoretical prediction, and demonstrated spin squeezing $\xi_{\rm R}^2 = -3.4(2)$~dB that is on par with the most recent few-particle experiments~\cite{frankeQuantumenhancedSensingOptical2023, ecknerRealizingSpinSqueezing2023, bornetScalableSpinSqueezing2023}.
The ability to implement time-reversal-like dynamics with a simple phase-update of the driving field enabled us to amplify a magnetic signal with a metrological gain $\textsl{G}=6.1(4)$~dB beyond the SQL. 

Single-spin squeezing  may be useful in the development of quantum sensors and atomic clocks~\cite{Pelzer2024Multi-ionDecoupling}. It is applicable to other qudit platforms that possess an electric quadrupole structure, such as high-spin nuclei of trapped ions~\cite{Loschnauer2025ScalableQubits, Shaniv2019QuadrupoleDecoupling}, in the solid state~\cite{ adambukulamHyperfineSpectroscopyFast2024, steinackerCoupling$^73$GeNuclear2025,travesedo2026precision}, or in optical tweezers~\cite{krondorferSingleQuditControl2025, ahmedCoherentControlHighDimensional2025}. Recently, spin squeezing by TACT has been achieved using stimulated Raman transitions in a single $^{40}$Ca$^+$ trapped ion \cite{ritchie2026tunable}. 

Future work will investigate the metrological advantage of entangling qudits that have been internally squeezed. A promising avenue to scale-up beyond a single $^{123}$Sb atom involves the coupling of multiple nuclei to a common electron, recently achieved using Sb$_2^+$ molecular implantation \cite{hsuSpinSpatialSpectroscopy2026}. Combined with high-fidelity entangling operations \cite{mkadzik2022precision}, this setup provides a rich platform to study quantum spin squeezing in multiple high-spin atoms.


\bibliography{references_squeezing}
\bibliographystyle{apsrev4-2}


\section*{Acknowledgments}
We thank Klaus M{\o}lmer for stimulating discussions. 
The research was funded by an Australian Research Council Discovery Project (project no. DP210103769)  and by the Australian Department of Industry, Innovation and Science (grant no. AUSMURI000002). A.M. acknowledges support from an Australian Research Council Laureate Fellowship (project no. FL240100181).
We acknowledge the facilities, and the scientific and technical assistance provided by the UNSW node of the Australian National Fabrication Facility (ANFF), and the Heavy Ion Accelerators (HIA) nodes at the University of Melbourne and the Australian National University. ANFF and HIA are supported by the Australian Government through the National Collaborative Research Infrastructure Strategy (NCRIS) program. Ion beam facilities employed by D.N.J. and A.M.J. were co-funded by the Australian Research Council Centre of Excellence for Quantum Computation and Communication Technology (Grant No. CE170100012).
B.W., X.Y., M.R.v.B., A.V. acknowledge support from the Sydney Quantum Academy. D.N.J. acknowledges the support of a Royal Society (UK) Wolfson Visiting Fellowship RSWVF/211016.
\section{Author contributions}
B.W. conceived and designed the experiments, with input from A.K., M.N, R.Y.S, M.R.vB, X.Y, S.H. A.V., A.M..
B.W. performed and analysed the measurements with input from A.K., M.N, R.Y.S, M.R.vB, X.Y, A.V., S.H., A.M.. D.H. and F.E.H. fabricated the device, with A.S.D.'s supervision, on materials supplied by K.M.I.. A.M.J., D.H. and D.N.J. designed and performed the ion implantation. B.W., A.K., M.N., A.V., D.H., A.M. wrote the manuscript, with input from all coauthors. A.M. supervised the project.

\section*{Competing interests:}
A.S.D. is the CEO and a director of Diraq Pty Ltd.. F.E.H. and A.S.D. declare equity interest in Diraq Pty Ltd. All other authors declare no competing interests.


\clearpage
\onecolumngrid

\renewcommand{\thefigure}{S\arabic{figure}}
\renewcommand{\thetable}{S\arabic{table}}
\renewcommand{\theequation}{S\arabic{equation}}
\renewcommand{\thepage}{S\arabic{page}}
\setcounter{figure}{0}
\setcounter{table}{0}
\setcounter{equation}{0}
\setcounter{page}{1} 
\begin{center}
\section*{Supplementary Materials for\\ \scititle}

	Benjamin~Wilhelm$^{1,2}$,
	Anders~Kringh{\o}j$^{1}$,
	Martin~Nurizzo$^{1}$
    Rocky~Y.~Su$^{1}$,
    Arjen~Vaartjes$^{1}$,
    Danielle~Holmes$^{1,2}$,
    Mark~R.~Van~Blankenstein$^{1,2}$,
    Xi~Yu$^{1}$,
    Kai-Syang~Hsu$^{1,2}$,
    Alexander~M.~Jakob$^{3}$,
    Fay~E.~Hudson$^{1,4}$,
    Kohei~M.~Itoh$^{5}$,
    Andrew~S.~Dzurak$^{1,2,4}$,
    David~N.~Jamieson$^{3}$,
    Andrea~Morello$^{1,2}$
    \ \\
	\small$^{1}$School of Electrical Engineering and Telecommunications, UNSW Sydney, Sydney, NSW 2052, Australia\\
	\small$^{2}$ARC Centre of Excellence for Quantum Computer Performance and Integration (QPI).\\
	\small$^{3}$School of Physics, University of Melbourne, Melbourne, VIC 3010, Australia.\\
    \small$^{4}$Diraq Pty. Ltd., Sydney, NSW, Australia.\\
    \small$^{5}$School of Fundamental Science and Technology, Keio University, Kohoku-ku, Yokohama, Japan.\\
	%
	\small$^\ast$Corresponding author. Email: a.morello@unsw.edu.au\\

\end{center}
\twocolumngrid            

\section*{Materials and Methods}
\subsection*{Measurement setup}
\label{supp:MeasurementSetup}
The device was mounted in a copper enclosure and wire-bonded to a gold-plated printed circuit board before mounting it in a superconducting solenoid. The system was operated in a Bluefors BF-LD400 cryogen-free dilution refrigerator at a base temperature of 50\,mK.

First, d.c. bias voltages were applied to all aluminium gates with a QDevil QDAC-II voltage source. Resistive combiners at room-temperature were used to combine d.c. voltages and a.c. signals from a quantum control system (Quantum Machines OPX+) for the fast donor gate and the SET plunger gate before being passed through an 80\,MHz low-pass filter at the mixing chamber plate; all other gates passed through a 20\,Hz low-pass filter.

Microwave pulses to induce electron spin resonance were generated by a Keysight E8267D vector source with a carrier frequency fixed to $38.988$~GHz. The frequency of the output microwave signal was varied within an experiment by using IQ modulation, where the radio-frequency inputs for the IQ mixer were provided by the quantum control system. For nuclear magnetic resonance, an additional analogue output channel of the quantum control system was used and combined with the microwave signal using a Marki DPX1721 diplexer before being sent to the on-chip broadband antenna.

The output of the single-electron transistor was passed through a transimpendance amplifier (Basel SP983c), followed by a voltage amplifier and low-pass filter. Finally, the signal was acquired and digitised using the quantum control system's analogue to digital converter.

\subsection*{Device Fabrication}
\label{supp:DeviceFabrication}
Our quantum device was made using Si metal-oxide-semiconductor processes on a 900-nm-thick epilayer of isotopically enriched $^{28}$Si deposited on a natural Si handle wafer with 730\,ppm residual $^{29}$Si. Ohmic leads were formed by thermal diffusion of phosphorous for n-type leads, and boron for p-type leads. The central 8-nm-thick high-quality ultra-dry gate oxide and surrounding 200\,nm-thick wet field oxide were grown in oxidation furnaces.
$^{123}$Sb$^+$ ions (10\,keV, $4\times10^{11}$\,cm$^{-2}$) were implanted at normal incidence into a 90\,nm x 100\,nm window defined in a poly(methyl methacrylate) mask. A 1000~$^{\circ}$C, 10\,s rapid thermal anneal in a nitrogen atmosphere was performed to electrically activate the donors and repair implantation damage. 
Nanoscale aluminium electrodes were deposited in three layers using electron beam lithography and physical vapor deposition. The layers are electrically insulated by a native Al$_2$O$_3$ oxide that was formed when the aluminium was exposed to air. A final forming gas anneal (400~$^{\circ}$C, 15min 95\,$\%$ N$_2$; 5\,$\%$ H$_2$) was performed to passivate interface traps.

\section*{Supplementary Text}
\subsection*{Nuclear spin readout}
\label{supp:NuclearSpinReadout}


Nuclear spin readout is performed by using an ancilla electron tunnel-coupled to a cold reservoir formed by the SET island~\cite{morelloSingleshotReadoutElectron2010a}.
First, the donor is neutralized by loading a spin down ($\ket{\downarrow}$) electron from the reservoir onto the donor when the gate voltages are tuned to the read position. In this case, hyperfine interaction $A$ between the electron and nucleus causes a nuclear-spin-dependent shift of the electron's resonance frequency resulting in eight individual nuclear-spin-dependent electron spin resonance (ESR) frequencies $\{f_{\mathrm{ESR}, m_I}\}_{m_I}$ of the electron.
The electron's spin state is flipped conditional on the state of the nucleus, and subsequently read out via spin-to-charge conversion.
Since the nuclear spin state is mostly unaffected by the electron tunneling, the readout allows a near-perfect quantum non-demolition (QND) measurement using the following sequence

\begin{enumerate}
    \item \textbf{Load an electron in the $\ket{\downarrow}$ state.} The energy levels of the donor and SET are set such that predominantly a $\ket{\downarrow}$ electron tunnels onto the donor. 
    \item \textbf{Flip the electron depending on the nuclear state.} We apply a chirped ESR pulse with its frequency centered around $f_{\mathrm{ESR}, m_I}$ to adiabatically invert the electron spin if the nucleus is in the $\ket{m_I}$ state [Laucht]. 
    \item \textbf{Read the electron via spin-to-charge conversion.} Since the electron was flipped depending on the nuclear spin state, measuring a $\ket{\uparrow}$ electron increases the confidence that the nucleus in the state $\ket{m_I}$
    \item \textbf{Repeat steps 1-3 for every $f_{\mathrm{ESR}, m_I}$.} In principle, an electron flip should only be detected for one particular $f_{\mathrm{ESR}, m_I}$ corresponding to the nucleus' state.
    \item \textbf{Repeat steps 1-4 to increase confidence of the nuclear state.} Imperfect readout or control fidelities can result in a false-positive or false-negative measurement outcome. We repeat the entire sequence multiple times to increase confidence of the nuclear state.
\end{enumerate}
After step 5, we determine the nuclear state with a majority vote by assigning the nucleus to the state $\ket{m_I}$ for which we detect the most electron spin flips.

\begin{figure}[ht!]
    \centering
    \includegraphics[width=\columnwidth]{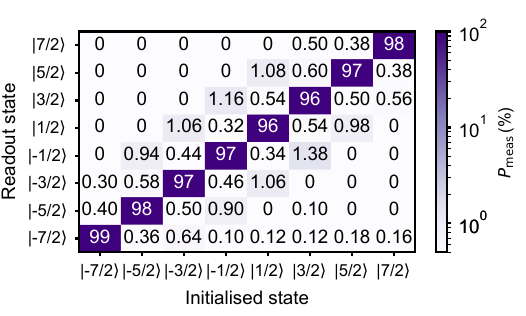}
    \caption{Characterisation of SPAM errors. We initialize an $\ket{m_I}$ eigenstate before performing a readout sequence on all states. The value of $P_\mathrm{meas}$ (expressed in percentage) represents the probability of finding the the nucleus in any of the other $\ket{m_I}$ eigenstates.}
    \label{fig:Supp:SPAM}
\end{figure}

State preparation and measurement errors (SPAM) are caused by ionization shock due to repetitive readout of the nuclear state~\cite{joeckerErrorChannelsQuantum2024}. We quantify the SPAM errors via the confusion matrix obtained by initializing a $\ket{m_I}$ eigenstate followed by a measurement of all $\ket{m_I}$ eigenstates to determine the measured state probability $P_\mathrm{meas}$. Intriguingly, the SPAM errors of the \Sb~donor are highly anisotropic, i.e. smaller for the states $\ket{\pm7/2}$ and increasing as $|m_I|$ is reduced (see Fig.~\ref{fig:Supp:SPAM}). The cause of the anisotropy is a mixing of the nuclear eigenstates due to the quadrupole interaction and can be reduced by using more elaborate readout protocols~\cite{vaartjes2026maximizing}.

\subsection*{Nuclear electric resonance}
\label{supp:NER}
\begin{figure}[ht!]
    \centering
    \includegraphics{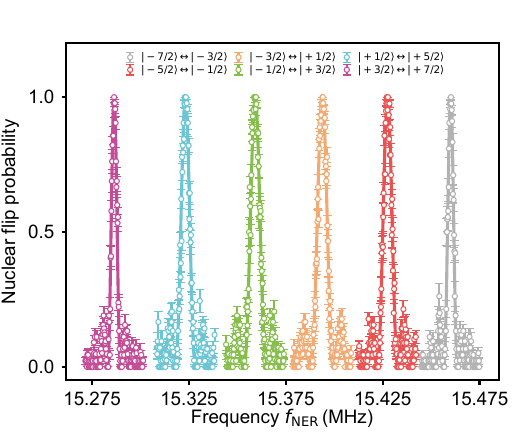}
    \caption{\textbf{Spectroscopy of the NER $\Delta m_I=\pm2$ transitions.} The solid lines show a fit to the Rabi formula with pulse time corresponding to the $\pi$-pulse duration to extract the resonance frequency. The peaks are nearly equidistant; the spacing between adjacent peaks corresponds to twice the quadrupole splitting $2f_\mathrm{q}\approx -35$~kHz}
    \label{fig:SuppSpectroscopy}
\end{figure}

To determine the resonance frequencies of the $\Delta m_I = \pm 2$ transitions, we perform NER spectroscopy. The nucleus is first initialised in a $\ket{m_I}$ eigenstate before a sinusoidal voltage with frequency $f_\mathrm{NER}$ is applied to the donor gate and the number of flips  between $\ket{m_I} \leftrightarrow \ket{m_I+2}$ is recorded. As we are interested in flip events between the $\ket{m_I} \leftrightarrow \ket{m_I+2}$, we only probe the subspace spanned by these two states. Figure~\ref{fig:SuppSpectroscopy} shows the six clear peaks separated by twice the quadrupole splitting $2f_\mathrm{q} = -35$~kHz.

\begin{figure*}[ht]
    \centering
    \includegraphics[width=\textwidth]{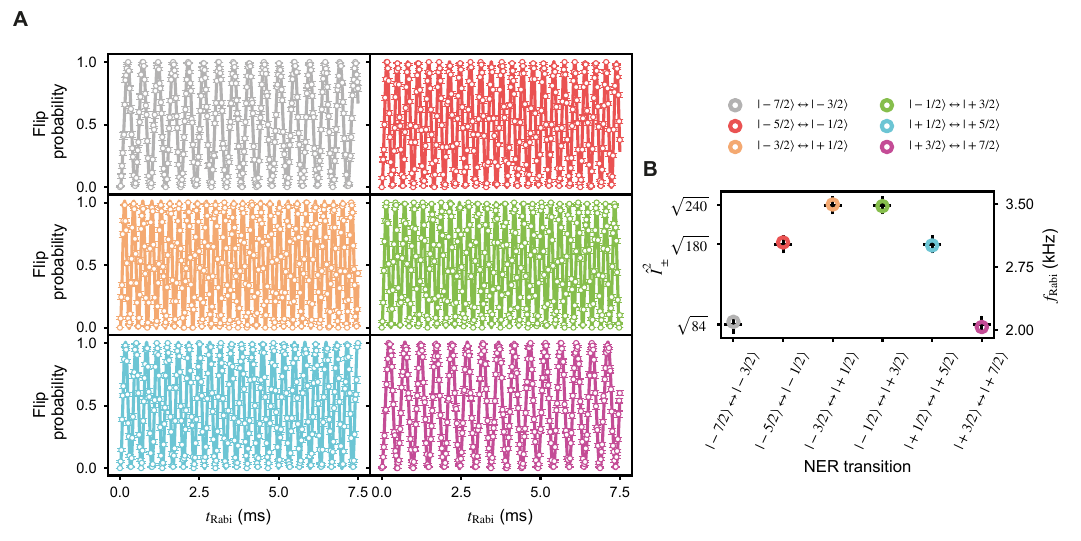}
    \caption{\textbf{Rabi oscillations of the different NER $\Delta m_I = \pm 2$ transitions.} \textbf{A} Nuclear flip probability as a function of the NER pulse duration $t_\mathrm{Rabi}$ for the different transitions. \textbf{B} Extracted Rabi frequencies $f_\mathrm{Rabi}$ for each transition. The black crosses represent the entries of the $I_\pm^2$ operator corresponding to each transition, normalised to the average Rabi frequency of the $\ket{-3/2} \leftrightarrow \ket{+1/2}$ and $\ket{-1/2} \leftrightarrow \ket{+3/2}$ transitions.}
    \label{fig:SuppRabi}
\end{figure*}

The strength $\chi$ of the TACT action is determined by the Rabi frequencies of the NER $\Delta m_I = \pm 2$ transitions. We measure the NER Rabi oscillations between the states $\ket{m_I} \leftrightarrow \ket{m_I+2}$ by applying a single-frequency voltage pulse with $80$~mV amplitude and sweeping the pulse duration $t_\mathrm{Rabi}$. From a sinusoidal fit to the data (Fig.~\ref{fig:SuppRabi}A) we extract the Rabi frequencies $f_\mathrm{Rabi}$ (Fig.~\ref{fig:SuppRabi}B). We observe that the Rabi frequencies (Fig.~\ref{fig:SuppRabi}B) naturally scale with the matrix elements of the $\hat{I}_\pm^2$ operators. 

\subsection*{Two-axis countertwisting from nuclear electric resonance}
\label{supp:TACTFromNER}
In this section we describe how nuclear electric resonance can be used to generate a two-axis countertwisting interaction for spin squeezing.
We first define a generalized rotating frame in which the time-dependent, nonlinear spin precession of the nucleus caused by the quadrupole is canceled.
Within this frame, we show how a multi-frequency modulation of the electric quadrupole interaction leads to nuclear electric resonance.
Finally, we demonstrate how under appropriate conditions, the multi-frequency drive directly implements the two-axis countertwisting Hamiltonian.

\subsubsection*{The generalized rotating frame}
The choice of a reference frame determines how any physical process is described.
A spin-1/2 system in the laboratory frame precesses at a frequency that corresponds to the energy difference between two eigenstates.
When the precession is not the main object of interest, a reference frame rotating with the qubit frequency can be defined such that the spin appears stationary, effectively canceling any phase accumulation.

Here we are dealing with a multi-level system with non-uniform energy spacings between adjacent levels. We thus need construct a generalized rotating frame that considers this more complicated setup.
In principle, the static Hamiltonian $\hat{\mathcal{H}}_{D^{+}}$ in the laboratory frame defined in Eq.~(\ref{eq:H_ion}) contains nonzero off-diagonal elements arising from the quadrupole coupling, that cause the eigenstates to be combinations of the $\ket{m_I}$ spin projections.
In practice, at a magnetic field $B_0 = 1.38$~T the off-diagonal elements are much smaller than the Zeeman energy, i.e. $Q_{\alpha\beta} \ll |\gamma_\mathrm{n}B_0|$, such that the off-diagonal elements of the quadrupole Hamiltonian $\hat{\mathcal{H}}_{Q}$ can be neglected.

When constructing the unitary transformation to obtain the rotating frame, we only consider the diagonal terms of $\hat{\mathcal{H}}_{D^{+}}$ such that to first order, the corrected energy is $E_{m_I} = -\gamma_\mathrm{n}B_0m_I + \bra{m_I}\hat{\mathcal{H}}_\mathrm{Q}\ket{m_I}.$
Next, we define the unitary transformation $\hat{\mathcal{U}}_{GRF} = \sum_{m_I} \exp(iE_{m_I}t/\hbar) \ket{m}\bra{m}$ that converts a quantum state $\ket{\psi}$ from the laboratory frame to the GRF via $\ket{\tilde\psi} = \hat{\mathcal{U}}_{GRF}^{\dagger}  \ket{\psi }$.
A Hamiltonian in the laboratory frame $\hat{\mathcal{H}}_{\mathrm{lab}}(t)$ then transforms accordingly via

\begin{equation}
    \hat{\mathcal{H}}_{\mathrm{GRF}}(t) = 
    \hat{\mathcal{U}}_{GRF}^{\dagger}
    \hat{\mathcal{H}}_{\mathrm{lab}}(t)
    \hat{\mathcal{U}}_{GRF}
    -  i\hbar \hat{\mathcal{U}}_{GRF}^{\dagger} \frac{\hat{\partial\mathcal{U}}_{GRF}}{\partial t}.
    \label{eq:SuppRotatingFrameTransformation}
\end{equation}

\subsubsection*{Multi-frequency modulation of the quadrupole interaction}
The key to obtain two-axis countertwisting is to use the transversal terms of the quadrupole interaction that enable nuclear electric resonance~\cite{asaadCoherentElectricalControl2020}.
Applying an oscillating voltage $V_\mathrm{gAC}$ to one of the aluminum donor gates deforms the electronic bonds around the donor nucleus, resulting in a modulation of the electric field gradient at the nucleus' position, which in return leads to a modulation $\delta Q_{\alpha\beta}(V_\mathrm{gAC})$ of the quadrupole interaction.
Here, we apply simultaneously six oscillating voltages with amplitudes $V_\mathrm{gAC, k}$ and frequencies $f_k+f_{k+1}$, resulting in the total Hamiltonian in the lab frame:

\begin{equation}
\begin{split}
    \hat{\mathcal{H}}_{\mathrm{lab}}(t) = \hat{\mathcal{H}}_{D^{+}}& + 
    \sum_{{k = 1}}^{2I-1} \cos(2\pi (f_k+f_{k+1})t+\varphi_k)\\ 
    &\sum_{{\alpha,\beta\in\{x,y,z\}}}\delta Q_{\alpha \beta}^k \hat{I}_{\alpha} \hat{I}_{\beta},
    \label{eq:SuppLabFrameH}
\end{split}
\end{equation}
where $\varphi_k$ denotes the phase of the $k$-th driving tone and we used $\delta Q_{\alpha \beta}^k = \delta Q_{\alpha\beta}(V_{\mathrm{gAC,}k})$.

Applying the transformation from Eq.~(\ref{eq:SuppRotatingFrameTransformation}) to $\hat{\mathcal{H}}_{\mathrm{lab}}(t)$ cancels the static terms and yields the interaction in the rotating frame.
After applying the transformation, we can distinguish between three classes of terms: diagonal terms $\bra{m_I}\delta Q_{\alpha\beta}\hat{I}_{\alpha}\hat{I}_\beta \ket{m_I} $, first off-diagonal terms $\bra{m_I} \delta Q^k_{\alpha \beta}\hat{I}_{\alpha}\hat{I}_\beta \ket{m_I+1}$ and terms in the second-off diagonal $\bra{m_I}\delta Q^k_{\alpha\beta}\hat{I}_{\alpha}\hat{I}_\beta\ket{m_I+2}$. In the GRF, the diagonal and first off-diagonal terms are multiplied by fast-oscillating functions at frequencies $\approx 2f_k$ and $\approx f_k$, respectively. Therefore, their effects average to zero over a period of the nuclear Larmor precession in the lab frame.

The terms in the second off-diagonal of the form $\bra{m_I}\delta Q^k_{\alpha\beta}\hat{I}_{\alpha}\hat{I}_\beta\ket{m_I+2} \neq 0$ enable NER $\Delta m = \pm 2$ transitions that are essential to our experiment.
Through the transformation into the GRF, these terms acquire an oscillating factor of the form $\cos(2\pi (f_k+f_{k+1}) + \varphi_k) e^{-i(E_{m_I}-E_{m_I+2})t/\hbar}$.
When a single driving tone is on resonance with the $\ket{m_I} \leftrightarrow\ket{m_I+2}$ transition, the Rabi frequency is determined by
\begin{equation}
\begin{split}
     f^\mathrm{Rabi,k}_{m_I\leftrightarrow m_I+2} = &
     |\delta Q_{xx}^k \bra{m_I} \hat{I}_x^2\ket{m_I+2}+ \\
     &\delta Q_{yy}^k \bra{m_I}\hat{I}_y^2\ket{m_I+2}+ \\
     &\delta Q_{xy}^k \bra{m_I}\hat{I}_x\hat{I}_y+\hat{I}_y\hat{I}_x\ket{m_I+2}|.
\end{split}
\label{eq:suppfRabi}
\end{equation}

Next, we decompose the driving fields into circular rotating fields by expanding the cosine term $\cos(2\pi (f_k+f_{k+1})t+\varphi_k) = \frac{1}{2}(e^{-i(2\pi (f_k+f_{k+1}) t + \varphi_k)}+e^{i(2\pi (f_k+f_{k+1})t + \varphi_k)})$.
Since each set of frequencies $f_k+f_{k+1}$ corresponds to an energy difference between next-neighbouring states, i.e. $f_k+f_{k+1} = |(E_{m_I} - E_{m_I+2})|/h$ we can make two assumptions.

\begin{enumerate}
    \item In the rotating wave approximation (RWA), we discard the counter-rotating terms that oscillate at twice the driving frequency $2(f_k + f_{k+1})$.
    \item Each NER driving tone only drives one resonant transition $\ket{m_I} \leftrightarrow \ket{m_I+2}$, and off-resonant effects can be neglected. This assumption is valid when the Rabi frequency is much smaller than the distance to a neighboring $\Delta m=\pm 2$ transition, i.e. $f^{\mathrm{Rabi,}k}_{m_I\leftrightarrow m_I+2}, \ll |2f_{\rm q}|\approx 35$~kHz.
\end{enumerate}

After incorporating these assumptions, the resulting Hamiltonian can be described by
\begin{equation}
    \begin{split}
        \hat{\mathcal{H}}_{\mathrm{GRF}} = \sum_k \frac{f^{\mathrm{Rabi},k}_{m_I\leftrightarrow m_I+2}}{2} 
        \big(&
        e^{-i\varphi_k }\ket{m_I+2} \bra{m_I} + \\
        &e^{i\varphi_k }\ket{m_I}\bra{m_I+2}
        \big).
    \end{split}
    \label{eq:SuppGRFHamiltonian}
\end{equation}

\subsubsection*{From multi-tone NER to two-axis countertwisting}
We now show how the Hamiltonian from Eq.~(\ref{eq:SuppGRFHamiltonian}) can be turned into the spin-7/2 two-axis countertwisting Hamiltonian, which reads, in matrix form:

\begin{widetext}
   \begin{equation}
    \begin{split}
    \hat{H}_\mathrm{TACT}/h &= \dfrac{\chi}{2i}(\hat{I}_+^2 - \hat{I}_-^2)\\
     &= \frac{\chi}{2i}
    \begin{pmatrix}
        0 & 0 & \sqrt{84} & 0 & 0 & 0 & 0 & 0 \\
        0 & 0 & 0 & \sqrt{180} & 0 & 0 & 0 & 0 \\
        -\sqrt{84} & 0 & 0 & 0 & \sqrt{240} & 0 & 0 & 0 \\
        0 & -\sqrt{180} & 0 & 0 & 0 & \sqrt{240} & 0 & 0 \\
        0 & 0 & -\sqrt{240} & 0 & 0 & 0 & \sqrt{180} & 0 \\
        0 & 0 & 0 & -\sqrt{240} & 0 & 0 & 0 & \sqrt{84} \\
        0 & 0 & 0 & 0 & -\sqrt{180} & 0 & 0 & 0 \\
        0 & 0 & 0 & 0 & 0 & -\sqrt{84} & 0 & 0
    \end{pmatrix}.
    \end{split}
    \label{eq:supp:TACTExplicit}
\end{equation} 
\end{widetext}

Starting from Eq.~(\ref{eq:SuppGRFHamiltonian}), we choose $\varphi_k = \pi/2,~ \forall$ $k$. This results in the time-independent Hamiltonian
\begin{widetext}
    \begin{equation}
\begin{split}
    &\hat{\mathcal{H}}_\mathrm{GRF}/h = \\ 
        & \frac{1}{2i}
        \begin{pmatrix}
        0 & 0 & f^\mathrm{Rabi,1} & 0 & 0 & 0 & 0 & 0 \\
        0 & 0 & 0 & f^\mathrm{Rabi,2} & 0 & 0 & 0 & 0 \\
        -f^\mathrm{Rabi,1} & 0 & 0 & 0 & f^\mathrm{Rabi,3} & 0 & 0 & 0 \\
        0 & -f^\mathrm{Rabi,2} & 0 & 0 & 0 & f^\mathrm{Rabi,4} & 0 & 0 \\
        0 & 0 & -f^\mathrm{Rabi,3} & 0 & 0 & 0 & f^\mathrm{Rabi,5} & 0 \\
        0 & 0 & 0 & -f^\mathrm{Rabi,4} & 0 & 0 & 0 & f^\mathrm{Rabi,6} \\
        0 & 0 & 0 & 0 & -f^\mathrm{Rabi,5}& 0 & 0 & 0 \\
        0 & 0 & 0 & 0 & 0 & -f^\mathrm{Rabi,6} & 0 & 0
    \end{pmatrix},
\end{split}
\label{eq:SuppAlmostTACT}
\end{equation}
\end{widetext}

where $f^{\mathrm{Rabi},k}$ denotes the Rabi frequency associated with the $k$-th resonant with the $\ket{7/2 + (k-1)}\leftrightarrow \ket{3/2+(k-1)}$ transition.
Now, one has to choose the Rabi frequencies such that their ratio matches the entries of Eq.~(\ref{eq:supp:TACTExplicit}).
The absolute values of the Rabi frequencies, determined by the amplitude of the oscillating gate voltages $V_{\mathrm{gAC}, k}$ will then determine $\chi$.

In our system, the ratios between Rabi frequencies naturally follows the entries of the TACT Hamiltonian (see Eq.~\ref{eq:suppfRabi}), such that we do not have to tune their ratios. In other words, the TACT Hamiltonian is obtained trivially by setting all NER driving tones to the same value $V_{\rm gAC},~ \forall k$.

\subsection*{Extracting the Bloch vector and orthogonal variance}
\label{supp:BlochVector}
Quantifying the evolution of the Wineland squeezing parameter $\xi_{\rm R}^2$ requires us to measure both the $z$-component of the Bloch vector $|\braket{\hat{I}_z}|$ and the variance orthogonal to it at different times $t_\mathrm{s}$.
We characterize the Bloch vector by applying a rotation around the $x$-axis $\hat{R}(\theta, \phi = 0)$ to the squeezed state $\ket{\psi_\mathrm{t_\mathrm{s}}}  = \zeta(t_\mathrm{s})\ket{-7/2}$ before making a projective measurement in $I_z$. The rotation effectively transforms the measurement basis to $\hat{I}_\theta =  \hat{R}(\theta, 0)^\dagger \hat{I}_z \hat{R}(\theta, 0)  = \hat{I}_z\cos(\theta)-\hat{I}_y\sin(\theta)$.

For a state that has undergone two-axis countertwisting, it is expected that the Bloch vector $\hat{\mathbf{I}}$ stays oriented along $z$ and $\braket{\hat{I}_x} = \braket{\hat{I}_y} = 0$. A rotation around $x$ therefore results in a sinusoidal oscillation of the measured $|\braket{\hat{I}_z}|$. To determine the length and orientation of the Bloch vector, we fit $|\braket{\hat{I}_z}|$ with a function of the form $y(\theta) = a\cos(\theta-\theta_0) + y_0$, such that $a$ corresponds to the length $|\braket{\hat{I} }|$ of the Bloch vector, $\theta_0$ determines its direction, and $y_0$ an offset due to imperfect SU(2) rotations.

A similar approach is used to measure the variance orthogonal to the Bloch vector. First, the squeezed state is rotated around different axes onto the equatorial plane with $\hat{R}(\theta = \pi/2, \phi)$, such that an $\hat{I}_z$ measurement basis is transformed to $ \hat{I}_\phi = \hat{R}(\pi/2, \phi)^\dagger \hat{I}_z \hat{R}( \pi/2, \phi) = \hat{I}_y\cos(\phi) - \hat{I}_x\sin(\phi)$, allowing us to measure the variance of the $\braket{\hat{I}_\phi}$ operator.
Next, we use a function of the form $V(\phi) = (V_\mathrm{max}-V_\mathrm{min})\sin(\phi-\phi_0)^2+V_\mathrm{min}$ fitted to $\mathrm{Var}(\hat{I}_\phi)$ to extract min[Var($\hat{I}_\phi$)] and the orientation of the squeezed axis determined by $\phi_0$.

When emulating an effective spin size larger than 7/2, the finite size of the available phase space limits the maximum variance we are able to observe. As a consequence, when analyzing the variance, $\braket{\hat{I}_\phi}$ is no longer described by a sinusoidal function and fitting $V(\phi)$ to the full dataset can overestimate the minimum variance. Hence, for effective spin sizes larger than 7/2, we restrict the fit to $V(\phi)$ to a small window around min[Var($\hat{I}_\phi$)]. 

\subsection*{TACT in subspaces and superspaces}
\label{supp:EmulatingSpins}
Being able to observe squeezing for different effective spin sizes requires us to precisely engineer the necessary interactions within the \Sb~nucleus' spin-7/2 system. First, we choose the mapping between the true spin states $\ket{m_I}$ and the states $\ket{m_{I'}}_\eta$ of the effective spin $I'$.
For half-integer $I' \leq 7/2$, the $\ket{m_I}$ eigenstates directly correspond to the $\ket{m_{I}}_\eta$ eigenstates, whereas for integer spins we choose $\ket{m_{I'}}_\eta = \ket{m_{I'} - 1/2}$ such that, for instance, the $\ket{m_I = -7/2}$ physical state represents the $\ket{m_{I'} = -3}_\eta$ state in a $I' = 3$ effective spin.
When the effective spin size is larger than the true spin size, we choose the lowest $\ket{m_{I'}}_\eta$ eigenstate to be encoded in the physical $\ket{-7/2}$ state to ensure the dynamics start with the spin initialized in a coherent spin state.
Thus, we use the encoding $\ket{m_{I'}}_\eta = \ket{m_{I'}+1/2}$ and $\ket{m_{I'}}_\eta = \ket{m_{I'}+1}$ for $I' = 4$ and $I' = 9/2$, respectively.

\begin{table*}[ht]
\caption{Relative rescaling factors to emulate different spin sizes.}
\label{supp:table:RescalingFactors}
\begin{tabular}{c|cccccc}
$2I$ 
  & $+7/2\leftrightarrow +3/2$ 
  & $+5/2\leftrightarrow+1/2$ 
  & $+3/2\leftrightarrow-1/2$ 
  & $+1/2\leftrightarrow-3/2$ 
  & $-1/2\leftrightarrow-5/2$ 
  & $-3/2\leftrightarrow-7/2$ \\
\hline
2 & 0              & 0                  & 0                   & $1/\sqrt{60}$     & 0             & 0             \\
3 & 0              & 0                  & $1/\sqrt{20}$       & $1/\sqrt{20}$     & 0             & 0             \\
4 & 0              & 0                  & $1/\sqrt{10}$       & $\sqrt{3/20}$     & $\sqrt{6/45}$ & 0             \\
5 & 0              & $\sqrt{2}/3$       & $\sqrt{3/10}$       & $\sqrt{3/10}$     & $\sqrt{2}/3$  & 0             \\
6 & 0              & $1/\sqrt{3}$       & $1/\sqrt{2}$        & $\sqrt{3/5}$      & $\sqrt{2/3}$  & $\sqrt{5/7}$  \\
7 & 1              & 1                  & 1                   & 1                 & 1             & 1             \\
8 & $\sqrt{3}$     & $\sqrt{2}$         & $\sqrt{5/3}$        & $\sqrt{3/2}$      & $\sqrt{7/5}$  & $2/\sqrt{3}$  \\
9 & $\sqrt{6}$     & $\sqrt{30}/3$  & $\sqrt{10}/2$  & $\sqrt{21/10}$    & $\sqrt{84/45}$& $\sqrt{12/7}$ \\
\hline
\end{tabular}
\end{table*}

Next, we need to rescale the amplitudes of the NER driving tones to emulate the TACT dynamics in the effective spin.
The relevant transition elements of the  $\hat{I}_\pm$ operators depend on the total spin size $I$ of the system and the corresponding $m_I \leftrightarrow m_I\pm2$ transition and can be found via
\begin{equation}
    \begin{split}
    &\beta_{m_I \leftrightarrow m_I \pm 2}  = \\&\sqrt{(I-m_I-1)(I-m_I)(I+m_I+1)(I+m_I+2)}.     
    \end{split}
    \label{supp:eq:TransitionElements}
\end{equation}
From the NER Hamiltonian in the GRF~(Eq.~(\ref{eq:SuppAlmostTACT})) it can be seen that by rescaling the Rabi frequencies, we obtain the TACT Hamiltonian for different spin sizes.
To emulate a different spin size $I'$ in the $I=7/2$ spin, we simply rescale the amplitudes of the corresponding NER driving tones by the ratio $a = \beta_{m_{I'}\leftrightarrow m_{I'}+2} / \beta_{m_{I}\leftrightarrow m_{I}+2}$.

The explicit rescaling factors for each driving tone are listed in table~\ref{supp:table:RescalingFactors}. It should be noted that if the NER values were rescaled by the factors in table~\ref{supp:table:RescalingFactors}, the strength $\chi$ of the TACT interaction would be kept constant. In the experiment, we chose instead the amplitudes such that the sum of all voltage tones was kept constant.

\subsection*{Phase coherence between magnetic and electric driving signals}
\label{supp:PhaseCoherenceNERNMR}
Since experiments performed in the main text rely on an interplay between signals sent to the coplanar waveguide antenna and signals sent to the donor gate (see Fig.~1B), phase coherence between the two signal paths needs to be preserved. A mismatch in the cable length, or frequency response of the filters, can introduce a phase delay between individual paths. Mechanical vibrations, or the use of different reference oscillators can lead to phase fluctuations that lead to decoherence.

\begin{figure}[ht!]
    \centering
    \includegraphics[width=\columnwidth]{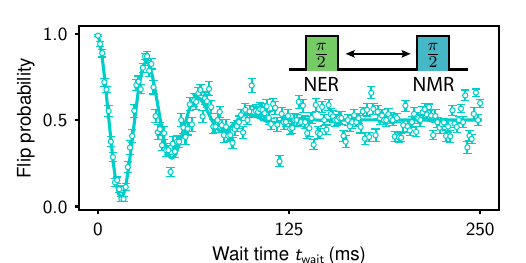}
    \caption{\textbf{Coherence between magnetic and electric drive.} The Ramsey sequence is applied on the $\ket{-1/2} \leftrightarrow \ket{1/2}$ transition with the first $\pi/2$ pulse being generated electrically via NER $\Delta m = \pm 1$, and the second $\pi/2$ pulse being generated via NMR. Both tones are applied on-resonance; a time-dependent phase shift is applied to the NMR pulse to induce oscillations in the nuclear flip probability. From an exponentially decaying sinusoidal fit we extract $T_2^* = 55(1)$~ms. }
    \label{fig:suppNERNMRRamsey}
\end{figure}

We test the phase coherence and offset with a Ramsey-type measurement in which the first $\pi/2$-pulse is applied electrically through the donor gate, and the second $\pi/2$- pulse is applied magnetically via the antenna. Starting in the $\ket{-3/2}$ state, we apply a NER $\Delta m_I = \pm 1$ pulse on the $\ket{-3/2} \leftrightarrow \ket{-1/2}$ transition, let the spin precess freely for duration $t_\mathrm{wait}$ before applying a NMR pulse with a time-dependent phase. From the results in Fig.~\ref{fig:suppNERNMRRamsey} we extract a coherence time of $T_2^* = 55(1)$~ms which is an order of magnitude larger than the pulse time required for the SU(2) rotations. This is consistent with a $T_{2,\mathrm{NMR}}^* = 51(1)$~ms coherence time for the same transition obtained when both $\pi/2$ pulses are NMR pulses.
Therefore, we conclude that phase-coherence between the NER and NMR drive is not a limiting factor.

\subsection*{Coherence of squeezed states}
\label{supp:PhaseCoherenceSqueezedState}
For the signal amplification by phase-reversal protocol in Fig.~\ref{fig:Figure5_Metrology}, it is essential that the phase relation between the squeezing and antisqueezing operation is well defined. In order to achieve a high metrological gain, it is necessary to create a highly-squeezed state. However, as the state evolves from a $\ket{-7/2}$ eigenstate to a squeezed state during the TACT sequence, it gradually becomes more sensitive to noise, leading to dephasing which could impact the metrological performance.

\begin{figure*}[ht!]
    \centering
    \includegraphics[width=\textwidth]{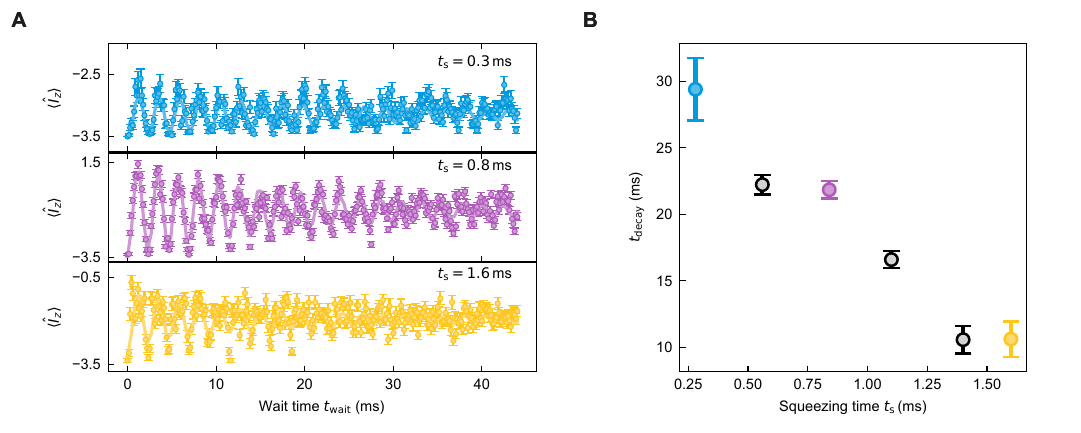}
    \caption{\textbf{Coherence of squeezed states as a function of squeezing time $t_\mathrm{s}$.} \textbf{A} With the nucleus initialized in $\ket{-7/2}$, we create a squeezed state by applying applying the TACT pulse $\zeta(t_\mathrm{s})$ and subsequently waiting for time $t_\mathrm{wait}$. After $t_\mathrm{wait}$, we undo the squeezing by evolving under the TACT Hamiltonian (Eq.~(\ref{eq:TACTHamiltonian}) before measuring $\braket{\hat{I}_z}$. Here, we choose a time-dependent phase of the TACT interaction phase $\varphi_\mathrm{s}(t_\mathrm{wait}) = \pi + t_\mathrm{wait}f_\varphi$, with $f_\varphi = 440$~Hz. Fitting an exponentially decaying sine curve  to our data, we extract the coherence time $t_\mathrm{decay}$ as the 1/$e$ time constant from the fit and find exponents $\alpha$ in the range $0.63 - 0.95$.
    \textbf{B} Extracted squeezed state coherence time $t_\mathrm{decay}$ as a function of squeezing time. The state with the highest metrological gain at $t_{\rm s}\approx 0.8$~ms has $t_\mathrm{decay}=19.5(9)$~ms, whereas more oversqueezed states exhibit a reduced coherence time. }
    \label{supp:Fig:SqueezedStateLifetime}
\end{figure*}

We quantify the coherence time of a squeezed state via a Ramsey-style measurement where the squeezing and antisqueezing operation are separated by a delay $t_\mathrm{wait}$.
Using a time-dependent phase $\varphi_\mathrm{s}(t_\mathrm{wait})$ on the antisqueezing pulse we induce oscillations of the measured $\braket{\hat{I}_z}$ operator, in addition to its decay caused by dephasing. The oscillatory decay is fit to a function of the form $\braket{\hat{I}_z}(t_\mathrm{wait}) = A\sin(2\pi f+\phi_0)\exp(-(t_\mathrm{wait}/t_\mathrm{decay})^\alpha)+y_0$, to extract the lifetime $t_\mathrm{decay}$ of the squeezed state.
From Fig.~\ref{supp:Fig:SqueezedStateLifetime}A we extract the coherence time $t_\mathrm{decay}$ of the squeezed state as a function of squeezing time $t_\mathrm{s}$, plotted in Fig.~\ref{supp:Fig:SqueezedStateLifetime}B. We find values of  $t_\mathrm{decay}$ in the range $10-25$~ms, much longer (Fig.~\ref{supp:Fig:SqueezedStateLifetime}B) than the time ($\lesssim 1$~ms) required to imprint the small phase that we measured.

\subsection*{Quantum Fisher information of squeezed states}
\label{supp:QFI}
We quantify the metrological potential of the states generated via two-axis twisting by considering the quantum Fisher information. For a general state $\rho$ undergoing a unitary evolution described by a Hermitian operator $\hat{O}$, the QFI is obtained by~\cite{pezzeQuantumMetrologyNonclassical2018, braunsteinStatisticalDistanceGeometry1994}
\begin{equation}
    \mathrm{QFI}(\rho, \hat{O}) = 2 \sum_{k,l} \frac{(\lambda_k-\lambda_l)^2}{\lambda_k + \lambda_l} |\bra{k}\hat{O}\ket{l}|^2,
    \label{eq:QFI}
\end{equation}
where $\lambda_k$ describes the eigenvalue of the corresponding eigenvector $\ket{k}$ of $\rho$.

In our case, we consider a signal imprinted by a spin rotation about an axis $\mathbf{n} = (n_x, n_y, n_z)$ generated by the $\hat{O} =  \mathbf{\hat I} \cdot \mathbf{n} = \hat{I}_xn_x+\hat{I}_yn_y+\hat I_zn_z$. To find the maximum QFI over all possible directions of $\mathbf{n}$, we consider the matrix~\cite{hyllusNotAllPure2010}
\begin{equation}
  \mathrm{QFI}_{\alpha \beta}(\rho, \hat{O}) = 2 \sum_{k,l} \frac{(\lambda_k-\lambda_l)^2}{\lambda_k + \lambda_l}
  \mathrm{Re}[ \bra{k}\hat{I}_\alpha\ket{l}\bra{l}\hat{I}_\beta\ket{k}],
  \label{eq:QFImatrix}
\end{equation}
for $\alpha, \beta \in \{x, y, z\}$.
The maximum QFI for state $\rho$ under linear rotation is then given by the maximum eigenvalue of Eq.~\ref{eq:QFImatrix}.

We determine the maximum QFI by evaluating Eq.~\ref{eq:QFImatrix} for the reconstructed density matrices $\rho$ at different squeezing times $t_\mathrm{s}$.
Uncertainties for the QFI are estimated using bootstrapping.
For each squeezing time $t_\mathrm{s}$, the outcome of the state populations of each tomography angle is resampled using a multinomial distribution, with the probabilities determined by the measured state probabilities.
The QFI is calculated as the mean from $1000$ resampled dataset and the errorbar determined by the $1\sigma$ standard deviation.

\subsection*{Modeling experimental imperfections}
\label{supp:Modelling}
There are several mechanisms that limit the fidelity of the TACT interaction and the resulting squeezing parameter $\xi_\mathrm{R}^2$. Here we list the dominant sources of infidelity and quantify their impact on the creation of squeezed states.

\begin{enumerate}
 
  \item In our system, the main contribution to dephasing comes from electric noise. Magnetic noise plays a smaller role, thanks to the use isotopically enriched $^{28}$Si. Electric noise can stem from either voltage fluctuations on the donor gates, e.g. due to noisy electronics, or from fluctuating charges around the donor. In both cases, electric noise disturbs the quadrupole interaction, leading to fluctuations in the $Q_{zz} \hat{I}_z^2$ parameter.

  Here, we numerically model the dephasing by computing the time evolution of the state with an added noise term $\epsilon_\mathrm{electrical}\hat{I}_z^2$ in the TACT Hamiltonian in Eq.~\ref{eq:TACTHamiltonian} or the Hamiltonian generating the rotation operator $\hat{R}(\theta, \phi)$. We assume $\epsilon_\mathrm{electrical}$ to be quasistatic over the course of an experiment and sample it from a normal distribution with width $\sigma_\mathrm{electrical} = 3$~Hz centered around $0$. This choice of $\epsilon_\mathrm{electrical}$ reproduces the $T_2^*$ values observed in this and similar devices~\cite{yuSchrodingerCatStates2025}.
  
  \item Control errors due to pulse miscalibration, or fluctuations in the instantaneous values of the resonance frequencies $f_k$, can lead to errors in the SU(2) rotations. Errors in SU(2) rotation can cause over- or underrotations during the tomography of the Bloch vector \MSV, or the orthogonal variance \Variance. Either error can ultimately lead to a decrease in $\xi_\mathrm{R}^2$.

  In our model, we assume a quasistatic variation of the SU(2) drive amplitude for each experiment. Similar to the electrical noise, we numerically determine the effect of the noise by evolving the state under a Hamiltonian of the form $\mathcal{\hat{H}}_\mathrm{NMR}/h = \dfrac{(1+\epsilon_\mathrm{Rabi})f_\mathrm{Rabi}}{2}\big[\hat{I}_x\cos\phi + \hat{I}_y\sin\phi \big]$ that generates the rotation operator $\hat{R}(\theta, \phi)$ in the GRF. For our simulations, we assume $\epsilon_\mathrm{Rabi}$ to be quasistatic and sampled from a normal distribution centered around 0 and width $\sigma_\mathrm{Rabi} = 0.05$. We assume that this uncertainty is mainly caused by the precision of our calibration of the Rabi frequency.

  \item 
  We model the effect of SPAM as a misassignment of the state populations using the confusion matrix from Fig.~\ref{fig:Supp:SPAM}. From the state populations, we then calculate $\braket{\hat{I}_z }$ and $\braket{\hat{I}_z^2 }$ to determine both the Bloch vector and variance.
\end{enumerate}

\begin{figure}
    \centering
    \includegraphics[width=\columnwidth]{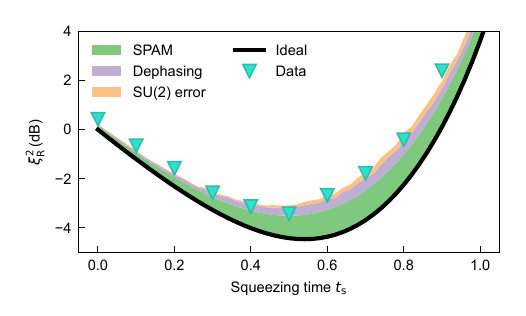}
    \caption{Effects of different error sources on the squeezing parameter $\xi^2_\mathrm{R}$. The contribution of each error source is modeled individually without considering correlations.}
    \label{fig:Supp:ErrorModel}
\end{figure}

We numerically simulate the experiments on the squeezing parameter for each source of error individually. From the results in Fig.~\ref{fig:Supp:ErrorModel}, we see that the contribution of SPAM errors to the overall reduction of squeezing parameter is the largest.
For a squeezed state along the equator of the Bloch sphere, most of the nuclear state population is concentrated in the $\ket{\pm1/2}$ states, which experience the strongest SPAM error due to the anisotropic nature of the ionisation shock.
The next largest source of error is dephasing due to the $\hat{I}_z^2$ operator, followed by control errors on the SU(2) operations.

\newpage

\newpage




\end{document}